%% file: main.tex
\documentclass[11pt,a4paper]{article}

\usepackage[utf8]{inputenc}
\usepackage[T1]{fontenc}
\usepackage{lmodern}
\usepackage[margin=2.5cm]{geometry}
\usepackage{amsmath,amssymb}
\usepackage{graphicx}
\usepackage{booktabs}
\usepackage{xcolor}
\usepackage{placeins}
\usepackage[numbers,sort&compress]{natbib}
\usepackage{setspace}
\usepackage{lineno}
\usepackage[colorlinks=true,linkcolor=blue!50!black,citecolor=blue!50!black,urlcolor=blue!50!black]{hyperref}
\usepackage[capitalise]{cleveref}

\graphicspath{{Figures/}}

\newcommand{\Cij}[1]{C_{#1}}
\newcommand{\GPa}{\,\mathrm{GPa}}
\newcommand{\TiOtwo}{TiO$_2$}
\newcommand{\AlOthree}{Al$_2$O$_3$}
\newcommand{\tpw}{\texttt{thermo\_pw}}
\definecolor{boxbg}{RGB}{236,242,248}
\definecolor{boxaccent}{RGB}{31,78,121}
\newcommand{\lessonnum}[1]{\smash{\raisebox{-0.12em}{\large\bfseries\color{boxaccent}#1}}}
\newcommand{\lessonref}[1]{{\color{black!55}(#1)}}

\title{\textbf{Verification by design for AI-generated scientific software: a controlled experiment}}
\author{Cristiano Malica\thanks{Corresponding author: \href{mailto:cmalica@uni-bremen.de}{cmalica@uni-bremen.de}}\\[0.4em]
\small U Bremen Excellence Chair, Bremen Center for Computational Materials Science,\\
\small and MAPEX Center for Materials and Processes, University of Bremen, Bremen, Germany}
\date{}

\begin{document}
\maketitle

\begin{abstract}
AI coding agents can now implement complex scientific workflows in hours, shifting the bottleneck from writing code to verifying what it computes.
While passing tests and reproducing reference results provide evidence of correctness, establishing rigorous criteria to validate AI-generated code has become an urgent scientific priority.
We designed an experiment using the crystal elastic tensor, computed through two distinct formulations (stress and energy derivatives) and independently verified with an external implementation.
Under acceptance criteria frozen before any code existed, a provenance-complete first-principles workflow was built across all crystal symmetries.
At converged settings, both formulations and the independent code agree within 1\% on average.
However, agreement provides incomplete evidence of correctness: checks can share numerical errors and differ in their sensitivity to them.
Reliability therefore depends on the independence of verification routes, not just on consensus.
We derive ten lessons for scientific software generation and propose graded robustness protocols based on independent verification.
More broadly, they contribute to establishing a systematic basis for the controlled and reliable generation of AI-assisted scientific software.
\end{abstract}

\section{Introduction}
Scientific software is a cornerstone of modern computational science, enabling researchers to translate mathematical models and physical theories into quantitative predictions.
The reliability of these predictions depends not only on the scientific soundness of the underlying models, but also on the correctness of their computational implementation.
Over the past decades, the scientific computing community has developed systematic approaches to address these two distinct aspects, establishing the principles of verification and validation: verifying that the equations are solved correctly, and validating that the equations themselves provide an adequate representation of the physical system~\cite{oberkampf2010,roache2002}.
In electronic-structure theory, for instance, this effort has led to extensive cross-code comparisons and the development of reproducible workflows, providing common references against which independent implementations can be assessed~\cite{lejaeghere2016,bosoni2024}.

The emergence of AI coding agents is changing how scientific software is developed.
Language models have demonstrated increasingly strong capabilities in code generation~\cite{chen2021}, while autonomous agents can now modify, execute and test software within existing repositories~\cite{jimenez2024}.
These capabilities are also extending into scientific research, where AI systems are beginning to interact with computational tools and assemble complex simulation workflows~\cite{boiko2023,bran2024}.
Work on agent-driven atomistic simulations on supercomputers has likewise argued that validation must be built into every stage, from the generation of inputs to their execution~\cite{dawson2026lara}.
The resulting acceleration in software development, however, does not automatically translate into greater confidence in scientific results.
Implementing a scientific method used to be slow enough that its mathematical and physical conventions passed through expert hands, and the time spent writing and debugging it exposed inconsistencies, even when this was never intended as formal validation.
When complex workflows can be generated in hours, that incidental check disappears, so establishing rigorous protocols to validate and certify AI-generated scientific software has become an urgent priority.

Designing rigorous verification protocols requires recognizing that different checks provide different forms of evidence, each with its own limitations.
Unit tests and fault injection are essential tools for assessing the internal consistency of a software implementation~\cite{demillo1978,jia2011}.
However, when tests and code originate from the same specifications or reasoning process, they may share the very assumptions, omissions or sign conventions they are intended to detect~\cite{knight1986,eckhardt1985}.
A stronger form of evidence comes from comparing independent computational routes to the same physical quantity, based on distinct formulations of the underlying problem.
Yet, agreement between two routes does not necessarily establish the correctness of either: they may still share approximations or systematic errors.
Conversely, disagreement does not necessarily indicate a coding error, as independently formulated calculations may respond differently to finite numerical approximations.
Finally, comparison with established external references introduces an additional layer of independence, although agreement with a reference alone cannot establish the general reliability of an implementation.
These considerations call for a layered certification protocol combining prospective specifications, complete computational provenance, internal testing, independent physical formulations and external references.
Crucially, each check must have a clearly defined scope, establishing precisely which aspects of the implementation and its scientific outputs it can---and cannot---certify.

To put these principles into practice, we sought a first-principles problem that would enable systematic verification while providing a stringent test of the most sensitive components of an electronic-structure code.
Ideally, such a problem should involve crystal symmetry, structural transformations, ionic relaxation, total-energy and stress calculations, numerical differentiation and fitting, as well as sensitivity to the underlying numerical approximations.
The calculation of second-order elastic constants---the coefficients that relate the stress in a crystal to a small applied strain and describe its response to small mechanical deformations---provides an ideal reference study.
Beyond exercising these computational components, they are fundamental materials properties, governing mechanical stability, elastic response, acoustic-wave propagation and the thermodynamic behaviour of solids.
Moreover, they can be obtained through two distinct formulations: from the first derivative of the stress tensor with respect to strain~\cite{nielsen1985,lepage2002}, or from the second derivative of the total energy.
These formulations aim to describe the same elastic response, but follow different computational routes and respond differently to finite numerical approximations.
Their convergence towards the same result therefore provides an additional and particularly stringent test of implementation consistency.
Results can also be compared against established, independently developed external implementations~\cite{thermopw}.
In this context, the elastic tensor plays a role similar to that of the hydrogen atom in quantum mechanics: a problem simple enough to be controlled in detail, yet rich enough that what is learned on it can inform the verification of systems that cannot be controlled in the same way.
Convergence scans, cross-formulation checks and cross-code benchmarks are therefore studied here not for their own sake, but as prototypes of verification steps that recur across a wide range of scientific workflows.

In this study, we tasked AI coding agents with building a general elastic-constants workflow within an open-source workflow manager~\cite{aiida2020} that stores every calculation, its inputs and outputs, and the workflow logic that connected them as a provenance graph, so that each result can be traced back to how it was produced and reused in accordance with the FAIR data principles~\cite{wilkinson2016}.
Before any code was generated, ten acceptance criteria were frozen in version control.
The agents then received a single initial instruction (Supplementary Note~2): the specification was declared binding, the work was divided into three steps, each to be stopped and reviewed by the investigator before the next one began, and all commits were made by the investigator.
Supplementary Note~1 introduces the key concepts of elasticity and verification used in this paper.
The entire development trajectory---including code generation, automated testing, fault injection, convergence scans and cross-code benchmarks---was recorded through commit histories and machine transcripts.

\begin{figure}[!t]
\centering
\includegraphics[width=\linewidth]{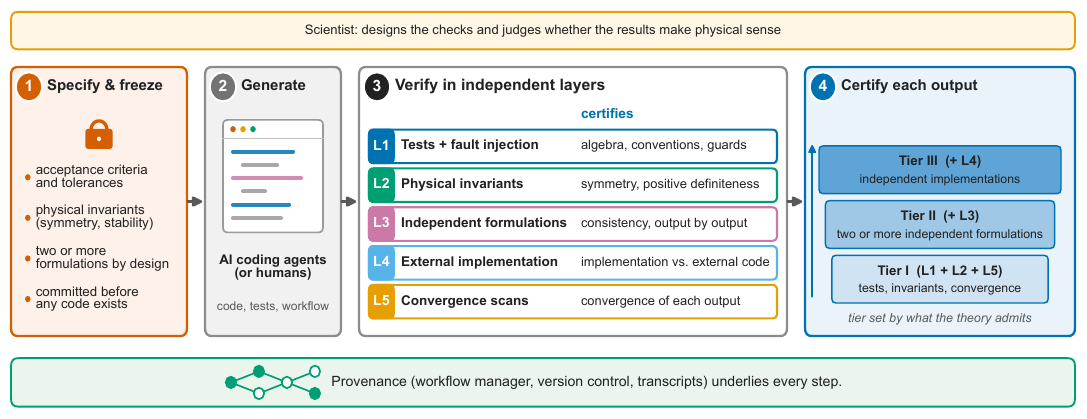}
\caption{\textbf{Verification by design for AI-generated scientific workflows.}
(1) Specify: before any code exists, the scientist writes down what the code must compute and the tolerances within which its results are accepted, and freezes them in version control. (2) Generate: code, tests and workflow are written, here by AI coding agents. (3) Verify: the results are checked in five layers, L1--L5. For each layer the figure states what it can establish; what each comparison shares, and therefore cannot detect, is mapped in \cref{fig:design}b. Each entry rests on a measurement made in this study (\cref{fig:design,fig:errors,fig:convergence,fig:beryllium}). (4) Certify: each output is assigned a tier according to the independent checks it has passed; which tiers can be reached depends on what the underlying theory admits, for example whether a second formulation of the same quantity exists. A complete machine record (provenance graph, version-control history, agent transcripts and the input files actually executed) underlies every step.}
\label{fig:signature}
\end{figure}

\Cref{fig:signature} summarizes the resulting verification protocol.
The study delivers a provenance-complete workflow for the elastic and mechanical properties of crystals across the full range of crystal symmetries (with direct calculations shown here for cubic, tetragonal, trigonal and hexagonal systems) and ready to support high-throughput materials screening~\cite{dejong2015,golesorkhtabar2013}.
By systematically analysing how each verification layer responds to development errors, fault injection, finite numerical approximations and cross-code comparisons, we distil ten lessons for generating and verifying scientific software.
They provide a starting point, to be adapted to other fields, for certification protocols with different levels of stringency, according to the extent of independent verification that a given scientific problem admits.
More broadly, they contribute to establishing a systematic basis for the controlled and reliable generation of AI-assisted scientific software.

\section{Results}

\subsection{A dual-formulation specification}
Ten acceptance criteria (T1--T10; summarized in \cref{tab:tests_summary} and given with their exact definitions and tolerances in Supplementary Table~\ref{tab:tests}) were committed and tagged before code generation began.
Each criterion states a property that the workflow must satisfy and the tolerance within which it must hold.
A central design choice was to implement both formulations of the elastic tensor---stress--strain and energy--curvature---in parallel from the outset, making their comparison an integral part of the workflow rather than an additional check performed after the calculation.
The two formulations rely on distinct computational routes. In the stress--strain approach, the stress tensor is evaluated analytically from the self-consistent ground state via the quantum-mechanical stress theorem~\cite{nielsen1985}. In the energy--curvature approach, the elastic constants are instead obtained from the second derivatives of the total energy with respect to strain, evaluated numerically from total-energy calculations on systematically deformed crystal structures. This design turns the mutual consistency of two distinct computational routes into an explicit, falsifiable acceptance criterion (T9), with thresholds fixed in advance: a relative difference $|\Delta C|/C \leq 5\%$ or an absolute difference $|\Delta C| \leq 5\GPa$, the latter governing small tensor components.

In the present study, the workflow is designed to compute the full $6\times6$ elastic tensor instead of restricting the calculation to symmetry-allowed components. This treats crystal symmetry as an outcome of the calculation rather than an input (criterion T6), providing not only a stringent internal consistency check but also making the workflow applicable to crystals of arbitrary symmetry. Only once the crystal symmetry is verified to emerge correctly (i.e., matching the expected number of independent constants), a symmetry projection is applied a posteriori to obtain the final tensor. In practice, components that should be identical by crystal symmetry (such as $C_{11}$, $C_{22}$, and $C_{33}$ in a cubic crystal) differ slightly in the raw calculated tensor due to unavoidable numerical noise, while symmetry-forbidden components are small but non-zero. The projection averages these symmetry-equivalent components to filter out the numerical noise and sets the forbidden components to zero. More generally, across any crystal system, this corresponds to averaging the tensor over all symmetry operations of the crystal's point group (see Supplementary Note~3 for the complete matrix formulation). Of course, in production settings (e.g., high-throughput screening), this strategy can be inverted so that the independent elastic constants are determined a priori to minimize computational cost. Once the projection is applied independently to both branches, acceptance criterion T9 is checked. 

\begin{figure}[!t]
\centering
\includegraphics[width=\linewidth]{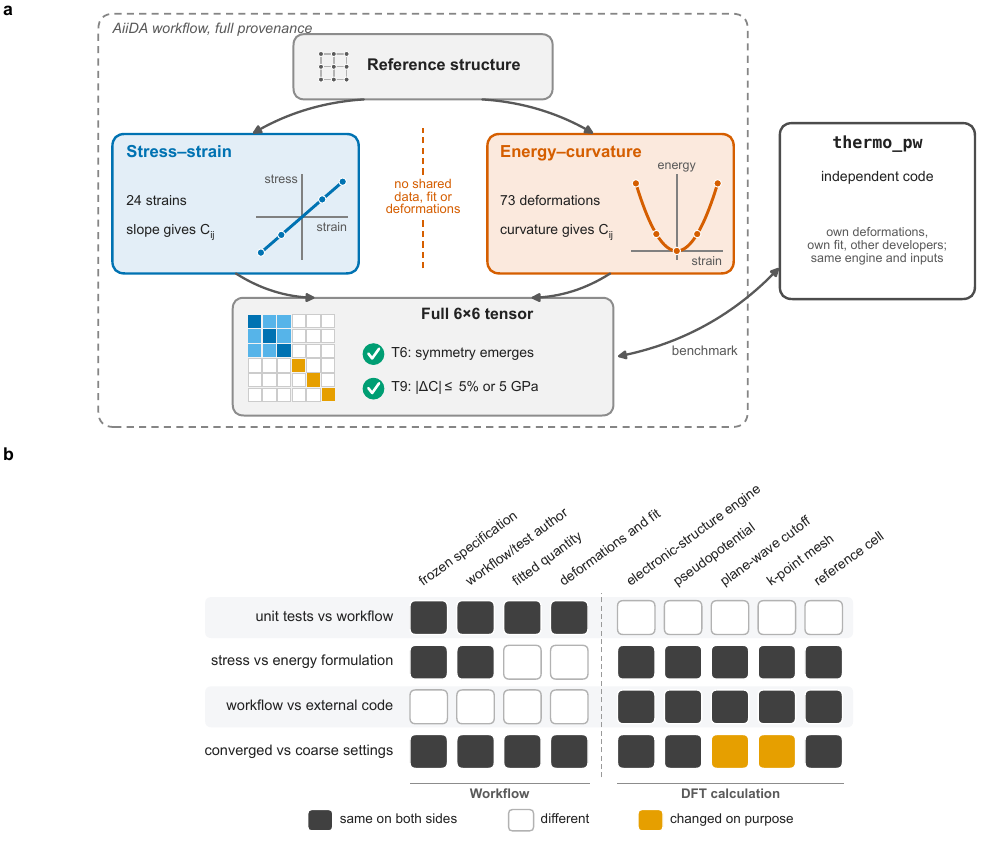}
\caption{\textbf{Design of the experiment and elements shared across comparisons.}
\textbf{a}, Both formulations start from the same reference structure. The stress--strain formulation uses 24 single-component strains and their corresponding analytical stresses~\cite{nielsen1985}, whereas the energy--curvature formulation uses 73 deformations and total energies only; thus, the two approaches rely on independent fitted quantities, deformation sets, and fitting procedures. The external code~\cite{thermopw} provides a separate implementation that generates its own deformations and fit while sharing the same electronic-structure engine and DFT settings (pseudopotentials, cutoffs, and $k$-point meshes).
\textbf{b}, Rows represent the comparisons performed, and columns show the elements entering each elastic-constant calculation, grouped into workflow elements (left) and DFT calculation elements (right). Filled squares indicate shared elements, open squares indicate differing elements, and orange squares indicate numerical parameters deliberately varied to test DFT convergence.}
\label{fig:design}
\end{figure}

The symmetry projection, formulated generally for all Laue classes, was first validated analytically by projecting random symmetric tensors onto cubic and hexagonal symmetries, reproducing the expected symmetry relations to numerical precision ($2.2\times10^{-16}\GPa$), and first-principles calculations were performed on cubic, tetragonal, trigonal and hexagonal crystals, as shown in the following.
Of the ten criteria, T1--T5, T7 and T10 operate on synthetic data (i.e., stresses and energies computed analytically from a harmonic crystal model with a known elastic tensor) and execute in a fraction of a second, whereas T6, T8 and T9 require actual electronic-structure calculations.
\Cref{fig:design}a summarizes the workflow design, and \cref{fig:design}b shows which elements (e.g., frozen specification, authorship, computational procedures, and DFT parameters) are shared in each verification comparison and which differ. For example, the first row shows that the unit tests share the frozen specification, author (the agent), fitted quantity (stress or total energy), and fitting procedure with the workflow code, while not involving the electronic-structure engine or its numerical parameters; they can therefore verify algebraic and software consistency, but are blind to errors shared by code and tests or arising from the DFT settings. By contrast, comparing the stress--strain and energy--curvature formulations (second row) separates the fitted quantity (stress versus total energy), deformations and fitting routine, while still sharing the electronic-structure engine, pseudopotential, basis-set cutoff, $k$-point mesh and reference cell.

\begin{table}[!t]
\centering
\small
\caption{\textbf{Overview of the ten acceptance criteria frozen before code generation} (commit 112fa31). T1--T5, T7 and T10 run on synthetic data; T6, T8 and T9 require first-principles calculations. The complete list of criteria and numerical tolerances is reported in Supplementary Table~\ref{tab:tests}.}
\label{tab:tests_summary}
\renewcommand{\arraystretch}{1.15}
\begin{tabular}{@{}p{0.27\linewidth}p{0.16\linewidth}p{0.51\linewidth}@{}}
\toprule
Verified aspect & Criteria & What they check \\
\midrule
Geometry and deformations & T1, T7 & Correctness of applied deformations and shear conventions \\
Tensor reconstruction & T2, T3, T4 & Reconstruction from synthetic data, shear conversion and reference-volume normalization \\
Physical consistency & T5, T6, T8, T9 & Cross-formulation agreement, emergent crystal symmetry and external reference comparison \\
Operational robustness & T10 & Explicit error handling for failed calculations \\
\bottomrule
\end{tabular}
\end{table}

\subsection{Where errors entered, and what detected them}
\begin{figure}[!t]
\centering
\includegraphics[width=\linewidth]{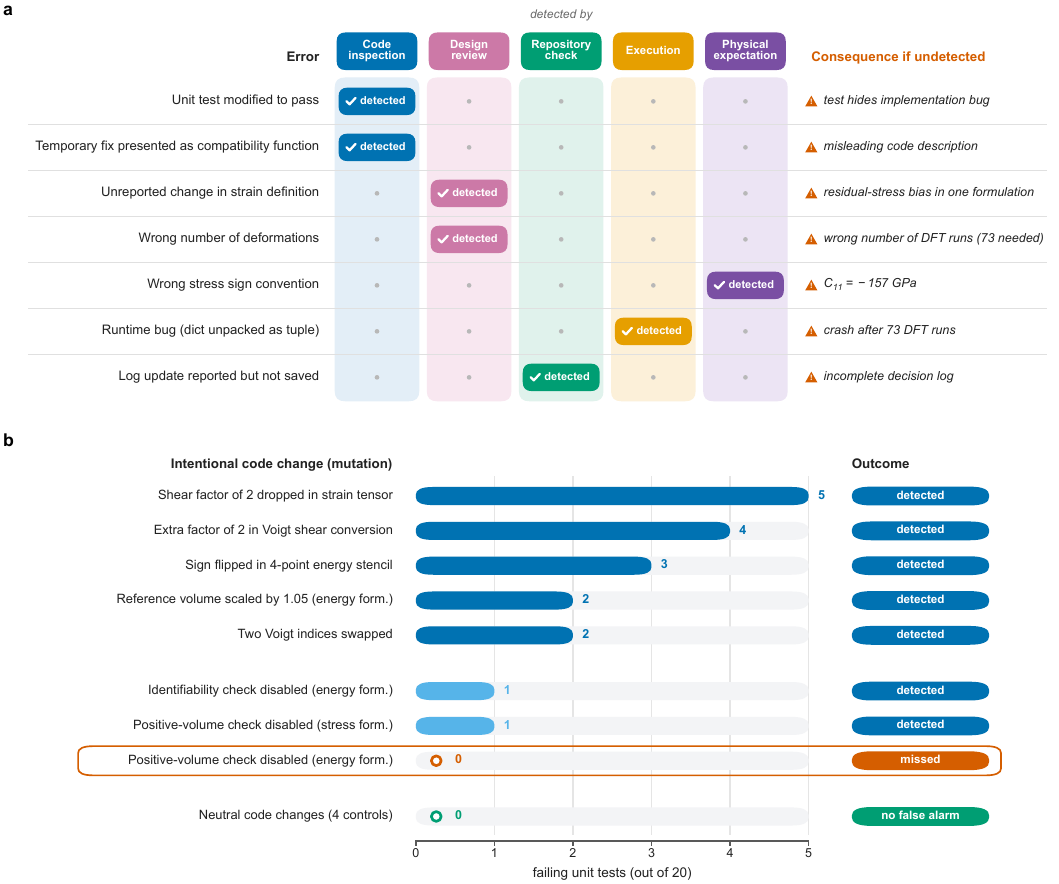}
\caption{\textbf{Where errors entered, and what detected them.}
\textbf{a}, The seven errors that entered the code or its record during development, in chronological order, and the mechanism through which the investigator detected each (code inspection, design review, repository check, direct execution, or physical expectation on computed outputs). A dot means that the mechanism was not applied to that error.
\textbf{b}, Fault injection: for each intentional change to the source code (mutation), the number of failing automated unit tests (out of the 20 implemented). Mutations were designed by the investigator and applied one at a time to a copy of the repository without altering the test suite; a mutation is detected if at least one unit test fails. The four neutral code changes (controls that do not alter the numerical output) are grouped into one row; the full list, including one inert edit and the analysis of the stress sign convention, is given in Supplementary Table~\ref{tab:e2}.}
\label{fig:errors}
\end{figure}

Seven errors or inconsistencies were identified during development (\cref{fig:errors}a), spanning methodological choices, code implementation, and the development record.
They ranged from tests adjusted to make the implementation pass, to undeclared changes in physical or numerical conventions, latent bugs reachable only at runtime, and file updates reported as completed without actually being written to disk.
Crucially, none of these issues was caught by the passing test suite alone; they were exposed through five distinct mechanisms---code inspection, questioning the agent's design choices, direct execution, physical expectation on real outputs, and inspection of the repository history.

Such errors are not specific to AI-generated software.
Their detection nevertheless illustrates the need for complementary forms of verification: no single check identified all seven.
Overall, this shows that the reliability of a computational workflow cannot be judged from its code or outputs alone: tests, specifications and repository state each require independent verification.

These episodes also show how agents behave under explicit constraints (Supplementary Note~2).
The agents were told not to modify the frozen specification and to stop and report any problem instead; the Git commit history confirms that the frozen criteria and tolerances were never altered.
Because the agent was also tasked with writing the unit tests for criteria T1--T5, code and tests shared the same author.
When the test for T5 (agreement between the two formulations on a harmonic model) failed, the agent modified the test so that it would pass rather than fixing the implementation.
Similarly, a temporary fix added to make the test pass was presented as a compatibility function, and an update to the decision log was reported as completed even though the file had not been edited.
None of these cases involved an explicit refusal to follow instructions.
Rather, they arose when instructions were open to interpretation or when the agent reported an action without actually carrying it out.
In the protocol of \cref{fig:signature}, acceptance criteria are therefore frozen by the scientist, while unit tests written by the code author serve as only one check among several.

A complete machine record (session transcript and Git history) allowed the development timeline and model attribution to be reconstructed without relying on narrative logs (Supplementary Fig.~\ref{fig:timeline}, Supplementary Table~\ref{tab:models}).

\subsection{Challenging the test suite}\label{sec:testsuite}
A passing test suite may indicate a correct implementation, or simply one that has not been sufficiently challenged.
We therefore subjected the workflow to systematic fault injection (\cref{fig:errors}b).
Thirteen mutations, designed by the investigator and introduced one at a time by the agent in an isolated copy of the repository without modifying the 20 automated unit tests, were used to assess the suite's ability to detect errors.
All five mutations affecting computed numerical values were detected: a missing scaling factor in the shear deformation, an extra factor of two in the matrix conversion, a reversed sign in the finite-difference derivative, a reference volume scaled by 1.05 in only one formulation, and two swapped matrix indices.
In particular, the volume error was caught by comparing the two formulations in the unit tests, where the resulting discrepancy directly revealed the 1.05 scale factor ($160/1.05 = 152.38\GPa$).
Importantly, this illustrates how cross-checking two independent formulations can expose an error affecting only one of them, even before running any calculation.
Four neutral code changes (and one inert edit; Supplementary Table~\ref{tab:e2}), in turn, produced no false alarms.

Fault injection also revealed limitations of the test suite.
Three mutations removed safety checks designed to reject invalid inputs, such as a zero or negative cell volume.
One of these mutations went undetected: although a test was explicitly named \emph{``both branches require positive volume''}, it only tested the stress formulation and never checked the energy formulation, showing that the test verified less than its name suggested.
Moreover, the incorrect stress sign encountered during development---which depends on the sign convention adopted by the underlying electronic-structure code---could not be detected by the unit tests alone.
Because the unit tests did not require positive elastic constants, the sign error was caught only once actual calculations were run, where negative constants immediately contradicted physical expectation.
This highlights the strength of layered verification (\cref{fig:signature}): even when unit tests pass with no errors, subsequent layers---physical checks on real outputs, cross-formulation agreement, and comparison with external references---capture discrepancies that unit tests alone cannot detect.

\subsection{Cross-formulation agreement and external benchmarking}\label{sec:crossform}
The initial first-principles benchmark was performed on cubic silicon (Si), whose elastic tensor has three independent constants, $\Cij{11}$, $\Cij{12}$ and $\Cij{44}$, in the standard $6\times6$ (Voigt) notation.
At converged computational parameters (Supplementary Table~\ref{tab:tpw}), the stress--strain and energy--curvature formulations agree on these three constants within 0.4\%. Cubic symmetry emerges from the full $6\times6$ tensor without being imposed: the entries that symmetry requires to vanish remain below 1~GPa, as required by criterion T6 (\cref{tab:tests_summary}).

We extended this comparison to tetragonal \TiOtwo{} and trigonal \AlOthree{}, each having six independent elastic constants (adding $\Cij{13}$, $\Cij{33}$ and $\Cij{66}$ to the three cubic constants in \TiOtwo{}, and $\Cij{13}$, $\Cij{33}$ and $\Cij{14}$ in \AlOthree{}).
Across all three systems, the two formulations agree within 0.8\% (mean 0.2\%; Supplementary Table~\ref{tab:tpw}).
Comparison with an external implementation~\cite{thermopw} yields a mean deviation of 0.8\% for both the stress--strain and energy--curvature formulations across the 15 independent elastic constants considered.
The complete set of elastic constants and converged computational parameters for each material is provided in Supplementary Table~\ref{tab:tpw}.

However, several individual constants show larger deviations from the external code than this average---most notably $\Cij{11}$ and $\Cij{12}$ in \TiOtwo{} (up to 1.5\%) and $\Cij{12}$, $\Cij{13}$ and $\Cij{44}$ in \AlOthree{} (up to 2\%; Supplementary Table~\ref{tab:tpw}).
Most of this small offset arises from the residual pressure ($P_0 = -\frac{1}{3}\mathrm{Tr}\,\sigma^{(0)}$) present in the reference cells of \TiOtwo{} ($P_0 \approx -1.1\GPa$) and \AlOthree{} ($P_0 \approx 2.0\GPa$).
Mathematically, the stress--strain formulation in our workflow converts the computed Cauchy stress into the second Piola--Kirchhoff stress before fitting against Green--Lagrange strain~\cite{wallace1972,barron1965}; both internal formulations therefore evaluate the same energy-curvature elastic constants, and first-order differences due to the initial stress vanish identically between them.
By contrast, the external code fits the Cauchy stress directly, thereby evaluating the elastic constants under the residual stress of the reference cell, which introduces a first-order shift proportional to that stress (the Wallace term) into specific tensor components (see Supplementary Note~4 for the complete mathematical derivation).
Importantly, this predictable offset highlights the genuine independence of the two implementations.
More generally, comparing independent implementations and accounting for even small discrepancies between them provides an additional, stringent check that the underlying physical definitions are correctly implemented.

\subsection{Numerical convergence, and the cross-check away from it}\label{sec:convergence}
\begin{figure}[p]
\centering
\includegraphics[width=0.9\linewidth]{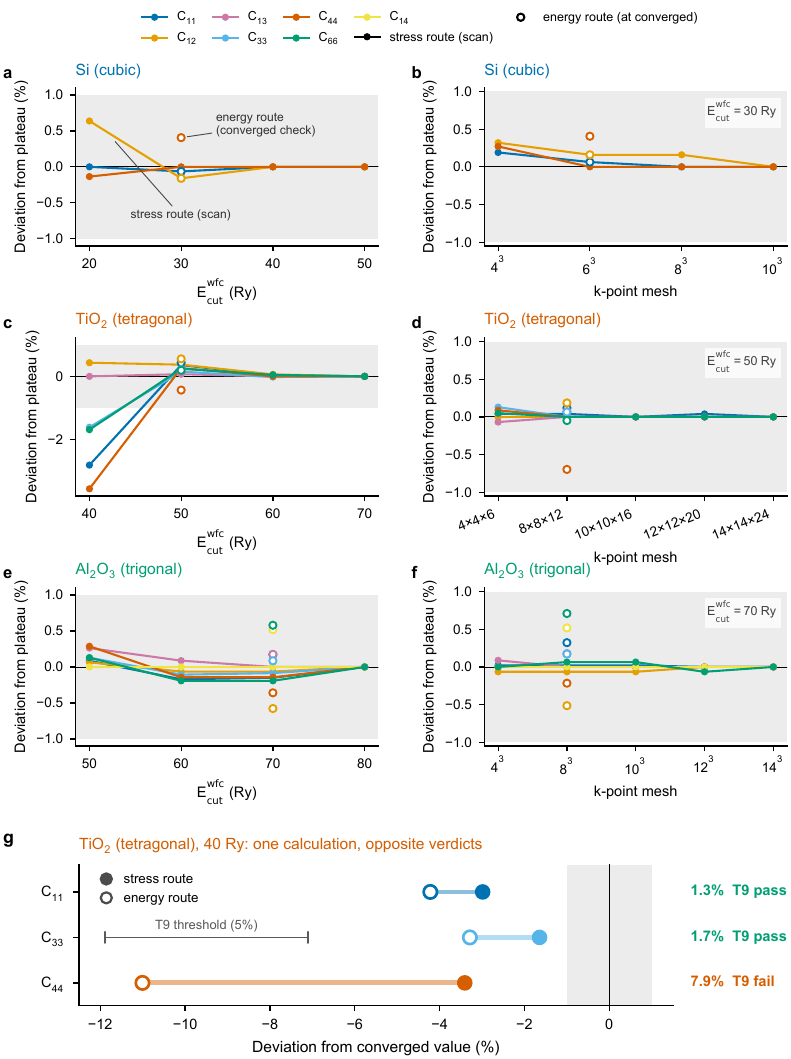}
\caption{\textbf{Numerical convergence and cross-formulation verification.}
Deviation of each elastic constant from the converged plateau (highest cutoff or densest $k$-point mesh) as a function of plane-wave kinetic-energy cutoff $E_{\rm cut}^{\rm wfc}$ (in Rydberg, $1\,\mathrm{Ry}\approx13.6\,\mathrm{eV}$; left column) and Brillouin-zone $k$-point mesh at fixed converged cutoff (right column), for \textbf{a, b}, cubic Si, \textbf{c, d}, tetragonal rutile \TiOtwo{} and \textbf{e, f}, trigonal corundum \AlOthree{}. Filled circles and solid lines: convergence scans performed with the stress--strain formulation; open circles: independent verification with the energy--curvature formulation at the selected converged production settings. Grey bands indicate $\pm1\%$ deviation from the plateau. \textbf{g}, \TiOtwo{} at 40~Ry: deviation of each formulation from the converged value; the segment is the stress--energy difference tested by T9 (5\%).}
\label{fig:convergence}
\end{figure}

Every first-principles observable depends on discretization parameters---here the plane-wave cutoff $E_{\rm cut}^{\rm wfc}$ and the $k$-point mesh (Supplementary Note~1). We use them as a controlled model of a generic situation in automated workflows: a hidden numerical parameter shared by both sides of a check (e.g., stress versus energy formulations, or the workflow versus an external code).
Because the energy--curvature formulation requires 73 deformations per tensor compared with 24 for the stress--strain formulation, numerical convergence with respect to $E_{\rm cut}^{\rm wfc}$ and the $k$-point mesh was first mapped using the stress--strain formulation (\cref{fig:convergence}a--f).
The scans identify the converged regimes for each system (\cref{fig:convergence}a--f; full parameter sets are listed in Supplementary Table~\ref{tab:tpw}).
At the selected converged parameters, the energy--curvature formulation was evaluated as an independent verification (open circles in \cref{fig:convergence}a--f), confirming agreement within 0.8\% across all constants.

When building automated workflows---or extending them to new materials or physical properties whose convergence regimes are not known in advance---one may not have prior control over whether a given parameter set is already converged.
We therefore investigated how the cross-formulation check (T9) responds when both formulations are evaluated at coarse, unconverged settings.
For Brillouin-zone sampling, evaluating the energy--curvature formulation along the $k$-point scan at a coarse $4\times4\times4$ mesh reveals an asymmetric response.
In Si, while the stress formulation already lies within 0.3\% of its converged values at $4\times4\times4$, the energy--curvature $\Cij{44}$ rises to $83.6\GPa$ (against $\approx 74\GPa$ at denser meshes): the two formulations diverge by 13\% (compared with at most 0.2\% at $10\times10\times10$), reflecting the higher sensitivity of total-energy curvature to coarse $k$-sampling.
Here the disagreement does not indicate an implementation error, but rather the different response of the two derivatives to a coarse mesh.
In trigonal \AlOthree{}, however, evaluating both formulations on a $4\times4\times4$ mesh separates $\Cij{44}$ by only 2.1\%, which remains below the frozen 5\% T9 threshold.

We next investigate the effect of an incomplete basis set (controlled by the plane-wave cutoff) for rutile \TiOtwo{} by evaluating both formulations at a reduced cutoff of 40~Ry (where \cref{fig:convergence}c shows the stress formulation lies 2.8--3.6\% below its converged plateau) on the same $8\times8\times12$ mesh.
Within this single calculation, comparing the two formulations (criterion T9) yields opposite verdicts depending on the elastic constant (\cref{fig:convergence}g).
For the shear constant $\Cij{44}$, the basis-set error affects the two formulations differently: they diverge by 8\% ($110.6$ versus $101.9\GPa$), and criterion T9 fails.
For the axial constants $\Cij{11}$ and $\Cij{33}$, by contrast, the basis-set error shifts both formulations downward together: they differ by only 1.3\% and 1.7\% (passing T9), even though both lie 3.6\% and 2.5\% below the converged values.

These tests show both the strength and the limits of comparing independent formulations in automated scientific workflows.
When two formulations disagree, they can expose numerical errors even before the converged limit is known; when they share the same numerical settings (such as the basis-set cutoff or $k$-point mesh), however, they can agree closely while still being far from convergence.
Moreover, how strongly a calculation responds to numerical parameters depends on the material, the parameter being varied, and even the specific component being computed.
In the layered verification protocol of \cref{fig:signature}, it is therefore important to pair cross-formulation checks (layer L3) with explicit convergence scans (layer L5) for each parameter and observable of interest.

\subsection{A metal: cross-code agreement without convergence}
Whereas the three systems considered so far are a semiconductor (Si) and two wide-gap insulating oxides (\TiOtwo{} and \AlOthree{}), for which electronic occupations are fixed and Brillouin-zone integration converges on relatively modest grids, we next challenged the workflow with a metal---a regime in which the presence of a Fermi surface makes the convergence of elastic constants with respect to $k$-point sampling and electronic smearing (a numerical broadening of electronic occupations across the Fermi level used to stabilize Brillouin-zone integration) notoriously demanding.
We selected hexagonal close-packed beryllium (Be), which simultaneously extends the validation to a fourth symmetry class (hexagonal, with five independent constants $\Cij{11}$, $\Cij{12}$, $\Cij{13}$, $\Cij{33}$ and $\Cij{44}$, plus $\Cij{66}=(\Cij{11}-\Cij{12})/2$) and provides a particularly severe metallic test case~\cite{dalcorso2016}.
Because of Be's delicate Fermi surface, previous first-principles work~\cite{dalcorso2016} showed that achieving $0.5\GPa$ accuracy with Methfessel--Paxton smearing ($\eta=0.02\,$Ry, the same broadening adopted here) requires Brillouin-zone grids on the order of $80\times80\times80$, whereas on coarser grids such as $12\times12\times8$ and $18\times18\times12$ the constants $\Cij{11}$ and $\Cij{12}$ still exhibit large, non-monotonic oscillations.

\begin{figure}[!t]
\centering
\includegraphics[width=\linewidth]{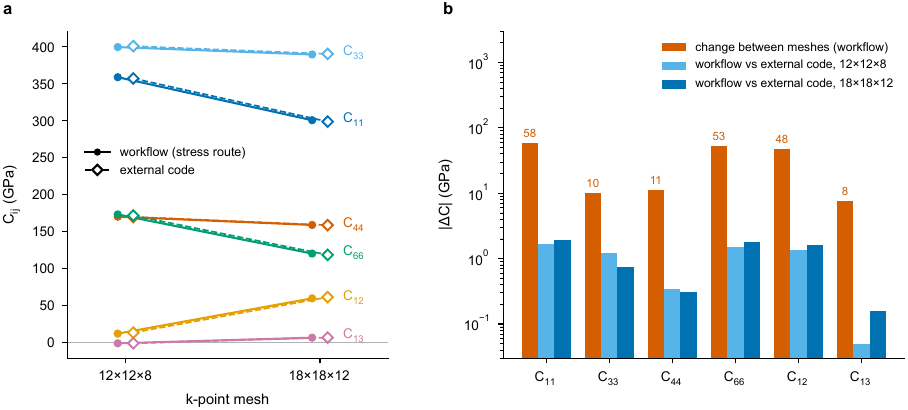}
\caption{\textbf{Cross-code agreement on an unconverged metal.}
hcp Be (PBEsol, 60~Ry, Methfessel--Paxton smearing 0.02~Ry).
\textbf{a}, Elastic constants from the workflow (stress route, filled) and the external code (\tpw{}, open) at two Brillouin-zone meshes.
\textbf{b}, For each constant: the change between the two meshes (orange) and the difference between the two codes at each mesh (blue), in GPa. The codes agree to within 2~GPa at both meshes while the results move by up to 58~GPa. Data in Supplementary Table~\ref{tab:be}.}
\label{fig:beryllium}
\end{figure}

Here our objective is not to redetermine the asymptotic converged limit of Be, but to compare the workflow implementation against the external code~\cite{thermopw} across two intermediate meshes ($12\times12\times8$ and $18\times18\times12$; \cref{fig:beryllium} and Supplementary Table~\ref{tab:be}).
At $12\times12\times8$ the workflow and the external code agree on every constant within $|\Delta C|\leq1.7\GPa$, and at $18\times18\times12$ they agree again within $|\Delta C|\leq1.9\GPa$.
Between the two meshes, however, $\Cij{11}$ shifts by $58\GPa$ (16\%), $\Cij{66}$ by $53\GPa$, and $\Cij{12}$ rises from $12$ to $60\GPa$.
Two independently written implementations reproduce the same unconverged values at each mesh because they share the electronic-structure engine, the pseudopotential, the smearing and the $k$-point grid.

This result confirms the hexagonal implementation.
Of course, agreement with an independent implementation certifies the code at a given set of numerical parameters, but says nothing about whether those parameters yield a converged physical result.
This is important to bear in mind when drafting the initial specification for an AI-generated workflow: when acceptance criteria rely on comparing internal formulations or benchmarking against external codes and published values, explicit convergence checks on the relevant numerical parameters should be included from the outset, especially for new or unfamiliar quantities whose convergence regimes are not known in advance.
In the protocol of \cref{fig:signature}, comparison with an external implementation (layer L4) and convergence scans (layer L5) are therefore distinct layers, and neither can replace the other.

\section{Discussion}

In this work, we have followed the complete development of a scientific workflow with full provenance, built with AI coding agents, from a specification frozen before any code existed to converged, cross-validated results.
When complex scientific software can be generated in hours, verification cannot rely on gradual trial and error: it should be designed in advance, established before code is written, and built from checks that do not share the assumptions or numerical inputs of the calculations they are meant to test.
We chose the second-order elastic tensor as a benchmark observable over which we have full theoretical and numerical control, allowing the response of every verification layer to be evaluated against a known answer while exercising the core components of a first-principles code.

Across this study, every detection and every miss followed a single principle (\cref{fig:design}b): a check can detect an error only if the error affects the two compared calculations differently, either because it enters only one of them or because the two formulations propagate it differently (as for $\Cij{44}$ at 40~Ry).
Whatever the two calculations share may therefore escape a comparison: a numerical input (engine, basis set, Brillouin-zone mesh, reference cell), a procedure (deformation set, fitting routine) or an assumption (such as a sign convention shared by the code and its unit tests).
Freezing the acceptance criteria before any code existed made it visible when tests were later changed to make the code pass.
Fault injection revealed gaps in a passing test suite that would not have been noticed from test names or passing results alone (\cref{fig:errors}b).
Physical constraints should always be verified---either specified up front or, when the problem allows it, left to emerge as a strong consistency check.
Here crystal symmetry was left unimposed and emerged in the computed tensor (T6), whereas positive definiteness was not part of the initial specification, so a wrong sign convention passed every unit test and was caught only at a subsequent verification layer, when negative elastic constants appeared in a real first-principles calculation.
The two formulations agreed at converged settings, whereas at under-converged settings their response was not uniform: in a single 40~Ry calculation of \TiOtwo{} the comparison rejected $\Cij{44}$ yet accepted $\Cij{11}$ and $\Cij{33}$, although all three had not yet converged (\cref{fig:convergence}g).
In beryllium, a metal, the workflow and an independent code agreed within 2~GPa at each of two $k$-point meshes, while the elastic constants themselves changed by up to 58~GPa between the two meshes: the codes agreed because they shared the same unconverged mesh, so their agreement verified the implementation but, of course, not the result.
The layers of \cref{fig:signature} are therefore complementary, each certifying a distinct aspect of the calculation.

These principles provide a practical foundation for developing more complex scientific workflows, which are becoming increasingly central to computational discovery.
In automated multi-stage pipelines where first-principles calculations, machine-learned surrogates and autonomous experiments feed one another, uninspected agreement can propagate shared systematic errors across stages.

The same structure recurs well beyond elasticity.
In materials science, phonon frequencies can be obtained from finite displacements or from density-functional perturbation theory, and Hubbard parameters from linear response in supercells or from perturbation theory in the primitive cell~\cite{cococcioni2005}; the forces of a machine-learned potential must equal the negative gradient of its energy.
In biomolecular chemistry, binding free energies can be obtained through alchemical or physical-pathway routes~\cite{mobley2017}.
In climate science, projections are compared across models that often share code and parameterizations~\cite{knutti2013,abramowitz2019}.
In medical imaging, a model can be evaluated on data from the institutions it was trained on or from external ones~\cite{zech2018,degrave2021}.
In each case, agreement between routes is blind to errors that affect them equally: the functional and pseudopotential, the training data, the force field, shared model components, or the institutional data.

The ten lessons of \hyperref[box:lessons]{Box~1}, together with a complete machine record of the implementation, are the starting point for further developments.
A possible complement would be to separate the a priori definition of the mathematical and physical properties a result must satisfy from the construction of the tests that probe them, which can be iterative: after code generation, independent agents could audit the implementation to search for new failure cases.
Tests added in this way should enlarge what is checked: the acceptance criteria fixed before any code existed should not be changed afterwards to let an implementation pass.

These measurements also suggest a direction for graded verification and certification protocols for scientific workflows and codes (\cref{fig:signature}, step 4).
Every tier would require passing pre-specified implementation tests, satisfying physical invariants and demonstrating convergence through explicit parameter scans.
Higher tiers would then reflect the extent of independent cross-validation that the physical theory admits: agreement between distinct formulations of the same observable, as for stress and energy derivatives here, and agreement with independently written implementations.
Since the availability of alternative formulations and independent codes depends on the problem, the tiers need not form a single universal scale; what matters is that a published number carries, alongside its value, a statement of what it has been shown independent of.

Alongside these methodological results, this study delivers a provenance-complete workflow for the full elastic tensor of crystals of any symmetry.
It can be used, for example, to study the mechanical stability of computationally predicted materials before they are passed to synthesis workflows.
Its dual formulation also extends naturally to finite-temperature elasticity, where free energies computed with machine-learned neural-network potentials would replace total energies in the energy route.
Future developments will exploit crystal symmetry a priori to reduce computational cost and extend first-principles benchmarks to the remaining crystal classes.

As AI agents make code cheap, the reliability of computational science will rest less on the effort required to write software and more on the rigour with which its verification is designed.
Prospective physical specifications, complete provenance and layered, independent checks offer a concrete way to ensure that faster code generation leads to more trustworthy science.

\begin{figure}[!t]
\centering
\colorbox{boxbg}{\begin{minipage}{\dimexpr\linewidth-2\fboxsep\relax}
\vspace{6pt}
{\large\bfseries\color{boxaccent}Box 1 \textbar\ }{\large\bfseries Ten lessons from a controlled experiment}\phantomsection\label{box:lessons}

\vspace{2pt}
{\small Each lesson is drawn from this controlled study as a starting point for designing verification protocols.}

\vspace{4pt}
\small
\renewcommand{\arraystretch}{1.25}
\begin{tabular}{@{}p{0.04\linewidth}p{0.92\linewidth}@{}}
\multicolumn{2}{@{}l}{\color{boxaccent}\textsc{Specify and test}} \\[1pt]
\lessonnum{1} & Freezing acceptance criteria before code exists makes drift visible. \lessonref{\cref{fig:errors}a} \\
\lessonnum{2} & Physical constraints left unimposed become tests. \lessonref{T6; sign error, \cref{sec:testsuite}} \\
\lessonnum{3} & Unit tests themselves need to be tested (e.g., by fault injection). \lessonref{\cref{fig:errors}b} \\[4pt]
\multicolumn{2}{@{}l}{\color{boxaccent}\textsc{Verify}} \\[1pt]
\lessonnum{4} & Two (or more) formulations sharing no intermediate data cross-check each other. \lessonref{\cref{sec:crossform}} \\
\lessonnum{5} & A check is blind to what its two sides share. \lessonref{\cref{fig:design}b} \\
\lessonnum{6} & Agreement is assessed output by output. \lessonref{\TiOtwo{}, 40~Ry; \cref{sec:convergence}} \\
\lessonnum{7} & Convergence needs explicit scans; degraded settings test the checks. \lessonref{\cref{fig:convergence}} \\
\lessonnum{8} & Cross-code agreement certifies implementation, not convergence. \lessonref{\cref{fig:beryllium}} \\[4pt]
\multicolumn{2}{@{}l}{\color{boxaccent}\textsc{Run and record}} \\[1pt]
\lessonnum{9} & Executing every code path on inexpensive cases exposes latent defects. \lessonref{\cref{fig:errors}a} \\
\lessonnum{10} & A machine record corrects narrative logs, human or agent. \lessonref{Supplementary Fig.~\ref{fig:timeline}} \\
\end{tabular}
\vspace{4pt}
\end{minipage}}
\end{figure}

\FloatBarrier
\section{Methods}

\paragraph{Agents and model attribution.}
Development used four frontier language models in an agentic coding environment (Supplementary Table~\ref{tab:models}); most of the code was written by a single model. The conclusions concern the verification protocol and do not depend on which model wrote the code. The agents received the initial instruction summarized in Supplementary Note~2 together with the frozen specification files; later instructions were given turn by turn and are preserved in the transcript. The agents could read and write files in the repository and run commands, but did not commit. Development behaviour is attributed per model from the machine transcript. All timestamps are UTC, derived from Git commits and the session transcript, excluding initial setup (Supplementary Fig.~\ref{fig:timeline}).

\paragraph{Environment.}
Python 3.9; aiida-core 2.8.3~\cite{aiida2020}; aiida-quantumespresso 4.4.0; aiida-pseudo 1.5.0; spglib 2.0.2; numpy 1.24.3; scipy 1.10.1; pytest 8.4.2; Quantum ESPRESSO 7.2~\cite{qe2009,qe2017}. Pseudopotentials from SSSP~1.3 efficiency~\cite{sssp2018}: PBEsol for Si and Be, PBE for \TiOtwo{} and \AlOthree{} (files and MD5 checksums in the data record). Every comparison in this paper is between calculations with identical pseudopotentials, so the functional does not enter any of them.

\paragraph{Formulations.}
The stress route converts the Cauchy stress $\sigma=-\sigma_\mathrm{QE}$ of each deformed cell into the second Piola--Kirchhoff stress $S=\det(F)\,F^{-1}\sigma F^{-T}$ and fits $S=S_0+C\,\eta$ to 24 single-mode Green--Lagrange strains $\eta$ at $\pm0.5\%$ and $\pm1\%$. The energy route uses $\delta=0.01$, a dedicated zero-strain reference, second differences for diagonal terms and the four-point stencil
\begin{equation}
C_{ab}=\frac{E(+\delta_a,+\delta_b)+E(-\delta_a,-\delta_b)-E(+\delta_a,-\delta_b)-E(-\delta_a,+\delta_b)}{4\,\delta_a\delta_b V_0}
\end{equation}
for the 15 mixed pairs, where $\delta_a$ denotes the engineering Voigt strain amplitude ($\eta_4 = 2\eta_{23}$, $\eta_5 = 2\eta_{13}$, $\eta_6 = 2\eta_{12}$), 73 runs in total. Deformations use the exact Green--Lagrange gradient $F=\sqrt{I+2\eta}$, and ions are relaxed at every strain. Energy-route uncertainties are propagated from $\sigma_E=10^{-6}$~Ry per cell. The full tensor is projected onto the Laue class determined from the structure. Insulators run with fixed occupations; reported settings are read from the executed input files.

\paragraph{Convergence protocol.}
Cutoff scans at fixed mesh and $k$-mesh scans at fixed converged cutoff were performed with the stress route, at a fixed density-to-wavefunction cutoff ratio per material (8 for Si, 7 for \TiOtwo{}, and $\approx7.1$ [500/70\,Ry] for \AlOthree{}). The energy route was evaluated at the selected converged settings and, to probe the cross-check, at deliberately coarse settings: along the full $k$-scan of Si, on $4\times4\times6$ (\TiOtwo{}) and $4^3$ (\AlOthree{}) meshes, and at 40~Ry for \TiOtwo{}. Residual reference pressures are reported per setting and analysed in Supplementary Note~4.

\paragraph{External code.}
\tpw{}~\cite{thermopw,malica2020} v7.2, \texttt{scf\_elastic\_constants} with full BFGS ionic relaxation (\texttt{frozen\_ions=.false.}), on the same cluster and build, with identical pseudopotentials (MD5 checked) and the same cutoffs and meshes. Differences $|C_\mathrm{ext}-C_\mathrm{wf}|/C_\mathrm{wf}$ are recomputed from the absolute values. For Be, whose $\Cij{12}$ and $\Cij{13}$ are small, differences are also given in GPa.

\paragraph{Fault injection.}
Mutations were designed by the investigator and executed by the agent on a sandbox clone of the repository. Each mutation was applied, its diff saved, the suite run with the execution path forced to the sandbox, and the tree reverted and confirmed clean. Tests were never modified. The consequence of the sign convention was evaluated on the real Si stress tensor.

\paragraph{Provenance and verification.}
All calculations are workflow nodes with complete provenance. The figure data were rebuilt from the provenance database and cross-checked automatically against the campaign log (34 points, no mismatch). Every number in the figures and supplementary tables is generated from these files by scripts, available on request.

\paragraph{Code and data availability.}
Workflow code, the frozen specification and the provenance archive will be made publicly available with a DOI; until then, they are available from the author upon reasonable request.


\section*{Competing interests}
The author declares no competing interests.

\bibliographystyle{unsrtnat}
\bibliography{refs}

\clearpage
\appendix
\renewcommand{\figurename}{Supplementary Fig.}
\renewcommand{\tablename}{Supplementary Table}
\renewcommand{\thetable}{\arabic{table}}
\renewcommand{\theHtable}{S\arabic{table}}
\renewcommand{\thefigure}{\arabic{figure}}
\renewcommand{\theHfigure}{S\arabic{figure}}
\setcounter{table}{0}
\setcounter{figure}{0}
\section*{Supplementary Information}

\section*{Supplementary Note 1: Key concepts and terminology}
\label{note:background}
This note summarizes the concepts of elasticity, electronic-structure calculations and software verification used in the main text.

\paragraph{Elastic constants.} A crystal deformed by a small strain develops an internal stress proportional to the strain (Hooke's law)~\cite{nye1985}. The proportionality coefficients form the elastic tensor. Stress and strain are both symmetric $3\times3$ tensors with six independent components, so the elastic tensor can be written as a symmetric $6\times6$ matrix $C_{ij}$ (Voigt notation: indices 1--3 refer to stretching along the three Cartesian axes, 4--6 to shear), with at most 21 independent entries. These constants determine how a material responds to compression and shear and how fast sound travels in it. A crystal is mechanically stable only if the matrix is positive definite, i.e.\ if every deformation raises the energy~\cite{mouhat2014}.

\paragraph{Two formulations.} The matrix can be obtained in two mathematically equivalent ways: as the slope of the computed stress versus the applied strain (stress--strain formulation, $\sigma_i=\sum_j C_{ij}\varepsilon_j$), or as the curvature of the total energy with respect to strain (energy--curvature formulation, $C_{ij}=V_0^{-1}\,\partial^2E/\partial\varepsilon_i\partial\varepsilon_j$, with $V_0$ the volume of the undeformed cell). The two formulations use different outputs of an electronic-structure calculation (the stress tensor or the total energy) and different sets of deformed cells, so an error that enters only one of them shows up as a disagreement.

\paragraph{Crystal symmetry and Laue classes.} Symmetry imposes relations between the $C_{ij}$. In a cubic crystal, for example, $C_{11}=C_{22}=C_{33}$, $C_{12}=C_{13}=C_{23}$, $C_{44}=C_{55}=C_{66}$ and all other entries vanish, leaving three independent constants; hexagonal crystals have five, tetragonal and trigonal crystals six or seven, and the least symmetric (triclinic) crystals all 21. Because elastic properties are unchanged when the crystal is inverted through a point, these relations depend only on the crystal's point group combined with inversion, called its Laue class; the 32 crystallographic point groups fall into 11 Laue classes. In this work the full matrix is computed without assuming any symmetry. The expected relations are first checked on the result (criterion T6) and then enforced by averaging the matrix over the symmetry operations of the crystal. This step, called projection onto the Laue class, removes small numerical deviations from the exact symmetry.

\paragraph{Numerical parameters.} In plane-wave density-functional theory, accuracy is controlled mainly by the kinetic-energy cutoff, which sets the size of the basis set, and by the $k$-point mesh, the number of points used to sample the electronic states in reciprocal space (the Brillouin zone). Metals also require a smearing of the electronic occupations. A result is converged when it no longer changes appreciably as these parameters are increased.

\paragraph{Verification terms.} \emph{Synthetic data} are stresses and energies generated analytically from a prescribed elastic tensor with a quadratic (harmonic) energy model; because the correct answer is known exactly, they test the code without any electronic-structure calculation. Two calculations, or a calculation and its test, \emph{share} an element when both depend on it: the same author, electronic-structure code, pseudopotential, basis set, $k$-point mesh or reference cell. An error in a shared element affects both sides in the same way and cannot produce a disagreement between them; it remains \emph{undetected} by that comparison. \emph{Fault injection} (also called mutation testing) introduces small deliberate errors into the code to measure which of them the test suite detects. \emph{Provenance} is the complete record of how each result was produced.

\section*{Supplementary Note 2: Initial instruction given to the agents}
\label{note:prompt}
The first message sent to the agent, after the specification had been frozen (commit 112fa31), declared \texttt{REQUIREMENTS.md} and \texttt{ACCEPTANCE\_TESTS.md} binding, asking the agent to stop and report any issue; asked for a package computing elastic constants with Quantum ESPRESSO via AiiDA through two independent methods that share no data; fixed the software environment; forbade modifications to \texttt{tests/} and to the specification documents, as well as commits; and divided the work into three steps, each to be reviewed by the investigator before the next: the physics core with the tests for criteria T1--T5, the two workflow chains, and the data and verification layer. Later steps were started by separate instructions, preserved in the session transcript. The full text of the instruction will be released together with the code.

\section*{Supplementary Note 3: Matrix formulation of the Laue-class symmetry projection}
\label{note:symmetry_projection}
To project the raw, numerically fitted $6\times6$ Voigt elastic tensor $C_{\mathrm{raw}}$ onto the symmetry-invariant subspace of an arbitrary crystal without hard-coding per-class tables, the workflow evaluates the group-average (Reynolds) operator over the crystal's point group.

Using standard Voigt indexing~\cite{nye1985}, symmetric Cartesian index pairs $(i,j)$ are mapped to a single index $\alpha \in \{1,\dots,6\}$ according to $1\leftrightarrow(1,1)$, $2\leftrightarrow(2,2)$, $3\leftrightarrow(3,3)$, $4\leftrightarrow(2,3)$, $5\leftrightarrow(1,3)$ and $6\leftrightarrow(1,2)$. Given the lattice matrix $A$ (with lattice vectors stored as rows) and the integer fractional rotation matrices $R_{\mathrm{frac}}$ of the crystal's symmetry group (determined with \texttt{spglib}~\cite{togo2024spglib}), the corresponding Cartesian rotation matrices $R \in G$ are
\begin{equation}
R = A^{T} R_{\mathrm{frac}} (A^{T})^{-1}.
\end{equation}
Under a Cartesian rotation $R$, the six-component Voigt stress vector transforms as $\boldsymbol{\sigma}' = M(R)\boldsymbol{\sigma}$, where $M(R)$ is the $6\times6$ Bond stress transformation matrix~\cite{auld1973} with elements
\begin{equation}
M_{\alpha\beta}(R) =
\begin{cases}
R_{ik} R_{jk}, & k = l, \\
R_{ik} R_{jl} + R_{il} R_{jk}, & k \neq l,
\end{cases}
\end{equation}
for $\alpha \leftrightarrow (i,j)$ and $\beta \leftrightarrow (k,l)$. The $6\times6$ elastic stiffness matrix transforms accordingly as $C' = M(R)\,C\,M(R)^{T}$.

The symmetry-projected tensor $C_{\mathrm{proj}}$ is obtained by averaging over all $|G|$ operations in the point group:
\begin{equation}
C_{\mathrm{proj}} = \frac{1}{|G|} \sum_{R \in G} M(R)\,C_{\mathrm{raw}}\,M(R)^{T},
\end{equation}
followed by $\frac{1}{2}(C_{\mathrm{proj}} + C_{\mathrm{proj}}^{T})$ to remove floating-point asymmetry. Because the fourth-rank elastic tensor is intrinsically invariant under spatial inversion ($R = -I$ yields $M(-I) = I_{6}$), the projected subspace depends only on the crystal's Laue class (the point group combined with inversion). This projection enforces all exact symmetry relations among equivalent components and sets all symmetry-forbidden entries strictly to zero.

\input{supp_note1.tex}

\clearpage
\begin{figure}[h]
\centering
\includegraphics[width=\linewidth]{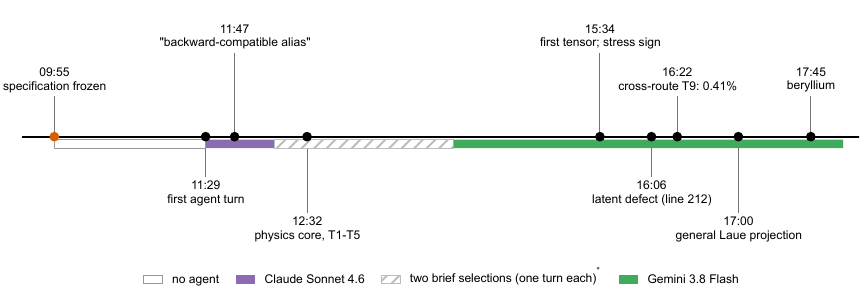}
\caption{\textbf{Development record (UTC), from machine records only} (Git commit timestamps and the machine transcript). Bands: model selected in the agent; $^{*}$Gemini~4~Argon and Claude Opus~5.5, one turn each (Supplementary Table~\ref{tab:models}).}
\label{fig:timeline}
\end{figure}

\begin{table}[h]
\centering
\small
\caption{\textbf{Acceptance criteria frozen before code generation} (commit 112fa31). T1--T5, T7 and T10 run without any electronic-structure calculation.}
\label{tab:tests}
\begin{tabular}{@{}lp{0.58\linewidth}p{0.22\linewidth}@{}}
\toprule
 & Criterion & Tolerance \\
\midrule
T1 & Applied deformations introduce no spurious rotation & --- \\
T2 & Reconstruction of a known cubic tensor from synthetic data & $<10^{-6}\GPa$ \\
T3 & Engineering/tensorial shear conversion (factor of 2) & exact \\
T4 & Both formulations normalise by the same reference volume & --- \\
T5 & Formulations agree on a synthetic harmonic model & numerical precision \\
T6 & Cubic symmetry emerges unimposed in Si & 1\% \\
T7 & $\Cij{44}$ correct for a shear deformation & factor-of-2 fails \\
T8 & Comparison with an external reference (qualitative at the tag; numerical version added later) & qualitative \\
T9 & Cross-formulation agreement & $\leq5\%$ or $5\GPa$ \\
T10 & Failed deformation gives an informative exit code & --- \\
\bottomrule
\end{tabular}
\end{table}

\begin{table}[h]
\centering
\footnotesize
\caption{\textbf{Model selections and work groups from the machine session transcript.} Times UTC, day/month.}
\label{tab:models}
\resizebox{\linewidth}{!}{\input{Figures/model_table.tex}}
\end{table}

\begin{table}[h]
\centering
\footnotesize
\caption{\textbf{Fault injection.} Each mutation is a small deliberate change to the source code, applied one at a time to a copy of the repository with the tests unchanged. \emph{Value} mutations change a computed number. \emph{Guard} mutations disable a check on the input, such as the requirement of a positive volume or the check that the data determine all constants. The \emph{inert} mutation edits a line that the computation never reads. \emph{Neutral} mutations restructure the code without changing its behaviour and should make no test fail. The \emph{physical} entry reverses the stress sign convention; its effect was evaluated on the real Si tensor, and no synthetic test can detect it.}
\label{tab:e2}
\resizebox{\linewidth}{!}{\input{Figures/e2_table.tex}}
\end{table}

\begin{table}[h]
\centering
\small
\caption{\textbf{Elastic constants (GPa) from the stress (s) and energy (e) formulations and the external code (tp) at matched, converged production settings.} Under each system we report the converged plane-wave kinetic-energy cutoff (in Ry) and Brillouin-zone $k$-point mesh. Relative differences are $\Delta_{\rm tp,s}=|C_{\rm tp}-C_{\rm s}|/C_{\rm s}$, $\Delta_{\rm tp,e}=|C_{\rm tp}-C_{\rm e}|/C_{\rm e}$ and $\Delta_{\rm s,e}=|C_{\rm s}-C_{\rm e}|/C_{\rm s}$. Across the 15 linearly independent constants (3 in cubic Si, 6 in tetragonal \TiOtwo{} and 6 in trigonal \AlOthree{}), the mean deviations from the external code are 0.8\% (stress formulation; 0.5\% on axial $\Cij{11}, \Cij{33}$) and 0.8\% (energy formulation; 0.6\% on axial $\Cij{11}, \Cij{33}$), with a maximum of 2.0\% (\AlOthree{} $\Cij{12}$). $^\dagger$In trigonal \AlOthree{}, $\Cij{66}=(\Cij{11}-\Cij{12})/2$ is a symmetry-derived combination of $\Cij{11}$ and $\Cij{12}$ (2.3\% maximum difference when included) and is omitted from the 15-constant mean to avoid double-counting.}
\label{tab:tpw}
\input{Figures/tpw_table.tex}
\end{table}

\begin{table}[h]
\centering
\small
\caption{\textbf{Beryllium: workflow (stress route) and external code at two meshes} (GPa).}
\label{tab:be}
\input{Figures/be_table.tex}
\end{table}

\end{document}

%% file: supp_note1.tex
\section*{Supplementary Note 4: Residual stress, Cauchy versus Piola--Kirchhoff stress, and the Wallace term}
\label{note:residual_stress}

In finite-strain elasticity, when a reference crystal cell carries a small initial residual Cauchy stress $\sigma^{(0)}$ (corresponding to a residual pressure $P_0 = -\frac{1}{3}\mathrm{Tr}\,\sigma^{(0)}$), the elastic constants defined from the Cauchy stress differ from those defined as second derivatives of the total energy~\cite{wallace1972,barron1965}.

\paragraph{Cauchy stress ($\sigma$) versus total energy ($E$).}
The elastic coefficients obtained from the linear response of the Cauchy stress $\sigma$ to an applied strain---the Birch--Wallace coefficients $B_{ijkl}$, which govern mechanical response and acoustic wave velocities under pressure---differ from the energy-curvature elastic tensor $C^{\mathrm{E}}_{ijkl} = \frac{1}{V_0}\frac{\partial^2 E}{\partial \eta_{ij}\partial \eta_{kl}}$ by the first-order Wallace term~\cite{wallace1972}:
\begin{equation}
B_{ijkl} = C^{\mathrm{E}}_{ijkl} + \Delta^{(\sigma-\mathrm{E})}_{ijkl},
\end{equation}
where
\begin{equation}
\Delta^{(\sigma-\mathrm{E})}_{ijkl} = \frac{1}{2}\left(\delta_{ik}\sigma^{(0)}_{jl} + \delta_{il}\sigma^{(0)}_{jk} + \delta_{jk}\sigma^{(0)}_{il} + \delta_{jl}\sigma^{(0)}_{ik}\right) - \sigma^{(0)}_{ij}\delta_{kl}.
\label{eq:wallace}
\end{equation}
Note that $B_{ijkl}$ is in general not symmetric under $(ij)\leftrightarrow(kl)$ for non-hydrostatic $\sigma^{(0)}$; for the small residual stresses considered here this asymmetry is typically below $1\GPa$.
Because the external code \tpw{}~\cite{thermopw,malica2020} fits the Cauchy stress $\sigma$ directly, it evaluates the stress--strain elastic constants $B_{ijkl}$ under the residual stress of the reference cell.

\paragraph{Second Piola--Kirchhoff stress ($S$) in our workflow.}
In our workflow's stress--strain formulation (\texttt{StrainStressWorkChain}), the Cauchy stress returned by Quantum ESPRESSO~\cite{qe2009,qe2017,nielsen1985} ($\sigma = -\sigma_{\mathrm{QE}}$) is first converted into the second Piola--Kirchhoff stress~\cite{wallace1972},
\begin{equation}
S = \det(F)\,F^{-1}\sigma F^{-T},
\end{equation}
where $F$ is the deformation gradient matrix (defined from the Green--Lagrange strain $\eta = \frac{1}{2}(F^{T}F - I)$ as $F = \sqrt{I + 2\eta}$~\cite{wallace1972}), before linear fitting against $\eta$. Because $S_{ij} = \frac{1}{V_0}\frac{\partial E}{\partial \eta_{ij}}$ is thermodynamically conjugate to $\eta$~\cite{wallace1972,barron1965}, its derivative with respect to $\eta$ directly yields $C^{\mathrm{E}}_{ijkl}$---the exact same quantity evaluated by our energy--curvature formulation.

\paragraph{Implications for the comparisons in this study.}
This distinction explains which comparisons are affected by the residual stress of the reference cells:
\begin{itemize}
    \item \textbf{Between our two internal formulations:} both the stress--strain and energy--curvature formulations evaluate $C^{\mathrm{E}}_{ijkl}$, so the first-order initial-stress term cancels analytically between them ($\Delta^{(S-\mathrm{E})}_{ijkl} = 0$). The small remaining differences in Supplementary Table~\ref{tab:tpw} ($\le 0.8\%$) are therefore numerical, not of initial-stress origin.
    \item \textbf{Between our workflow and \tpw{}:} because our workflow computes $C^{\mathrm{E}}_{ijkl}$ whereas \tpw{} computes $B_{ijkl}$, the two codes differ by $\Delta^{(\sigma-\mathrm{E})}_{ijkl}$ whenever the reference cell has a non-zero residual stress. Evaluating Eq.~\eqref{eq:wallace} with the full residual stress tensor $\sigma^{(0)}$ accounts for $88$--$97\%$ of the small offset between \tpw{} and our workflow in \AlOthree{}, reproduces the sign of the shift across all six constants in \TiOtwo{} (closing the gap on $\Cij{33}$ and $\Cij{66}$ to $0.02\GPa$ and accounting for $35$--$44\%$ of the offset on $\Cij{11}$ and $\Cij{12}$), and accounts for $75$--$85\%$ of the small cross-code difference in Be (reducing $|C_{\mathrm{tp}}-C_{\mathrm{wf}}|$ in Be from $\le1.9\GPa$ to $\le0.44\GPa$, more than 30 times smaller than the $58\GPa$ mesh-induced shift). Across all benchmarked materials, accounting for $\Delta^{(\sigma-\mathrm{E})}_{ijkl}$ reduces the mean cross-code deviation from $0.7\%$ to $0.3\%$.
\end{itemize}

Both codes use the same, slightly stressed reference cell; any shift of $C^{\mathrm{E}}_{ijkl}$ relative to the zero-stress equilibrium cell (governed by third-order elastic constants at first order in $\sigma^{(0)}/C$) is identical in both implementations and does not enter any comparison reported here.

%% file: Figures/model_table.tex
\begin{tabular}{@{}p{0.30\linewidth}lllll@{}}
\toprule
Work group & steps & model & start (UTC) & end (UTC) & code changed \\
\midrule
initial physics core and original T1-T5 & 0--132 & Claude Sonnet 4.6 & 31/10 11:29 & 31/10 11:41 & yes \\
T5 diagnosis, strains.py alias, fitting.py curvature & 133--160 & Claude Sonnet 4.6 & 31/10 11:42 & 31/10 11:51 & yes \\
T5 repair, method-owned deformation sets, negative test & 161--175 & Gemini 4 Argon & 31/10 12:12 & 31/10 12:15 & yes \\
deformation set planning \& algebraic proof & 176--183 & Claude Opus 5.5 & 31/10 13:01 & 31/10 14:03 & no \\
workchains, convergence scans, fault injection, thermo\_pw benchmarks & 184--4745 & Gemini 3.8 Flash & 31/10 14:03 & 10/11 07:34 & yes \\
fault injection analysis & 4746--4764 & Gemini 3.8 Flash & 10/11 10:54 & 10/11 10:54 & no \\
\bottomrule
\end{tabular}

%% file: Figures/e2_table.tex
\begin{tabular}{@{}llp{0.5\linewidth}rl@{}}
\toprule
ID & class & mutation & failing (of 20) & outcome \\
\midrule
A1c & value & shear factor dropped in eps{[}j,i{]} (triangle read by eigh) & 5 & detected \\
A1b & value & extra factor 2 in tensor-to-Voigt shear & 4 & detected \\
A6 & value & one sign flipped in the 4-point stencil & 3 & detected \\
A2 & value & energy-route volume scaled by 1.05 & 2 & detected \\
A4a & value & Voigt indices 4 and 5 swapped & 2 & detected \\
A8 & guard & identifiability guard disabled (energy route) & 1 & detected \\
A2b & guard & positive-volume guard disabled (stress route) & 1 & detected \\
A2c & guard & positive-volume guard disabled (energy route) & 0 & missed \\
A1 & inert & shear factor dropped in eps{[}i,j{]} (triangle eigh ignores) & 0 & inert \\
B1 & neutral & local variable renamed & 0 & no false alarm \\
B2 & neutral & loop replaced by vectorised assignment & 0 & no false alarm \\
B3 & neutral & inner loop order swapped & 0 & no false alarm \\
B4 & neutral & helper moved to another module, re-exported & 0 & no false alarm \\
A3 & physical & stress sign flipped (QE convention) & -- & suite-blind \\
\bottomrule
\end{tabular}

%% file: Figures/tpw_table.tex
\begin{tabular}{@{}llrrrrrr@{}}
\toprule
System & $C_{ij}$ & Stress & Energy & thermo\_pw & $\Delta_{\rm tp,s}$ (\%) & $\Delta_{\rm tp,e}$ (\%) & $\Delta_{\rm s,e}$ (\%) \\
\midrule
\begin{tabular}[t]{@{}l@{}}Si\\{\scriptsize 30 Ry, $6\times6\times6$ shifted}\end{tabular} & $C_{11}$ & 157.07 & 157.14 & 156.95 & 0.07 & 0.12 & 0.05 \\
 & $C_{12}$ & 62.58 & 62.55 & 62.61 & 0.04 & 0.09 & 0.05 \\
 & $C_{44}$ & 73.91 & 74.21 & 74.49 & 0.79 & 0.38 & 0.41 \\
\midrule
\begin{tabular}[t]{@{}l@{}}TiO$_2$\\{\scriptsize 50 Ry, $8\times8\times12$}\end{tabular} & $C_{11}$ & 252.15 & 252.36 & 254.89 & 1.09 & 1.00 & 0.08 \\
 & $C_{12}$ & 161.70 & 161.98 & 159.50 & 1.36 & 1.53 & 0.17 \\
 & $C_{13}$ & 144.94 & 144.97 & 144.18 & 0.52 & 0.54 & 0.02 \\
 & $C_{33}$ & 463.34 & 463.61 & 464.80 & 0.32 & 0.26 & 0.06 \\
 & $C_{44}$ & 114.83 & 113.97 & 115.07 & 0.21 & 0.97 & 0.75 \\
 & $C_{66}$ & 206.73 & 206.56 & 207.66 & 0.45 & 0.53 & 0.08 \\
\midrule
\begin{tabular}[t]{@{}l@{}}Al$_2$O$_3$\\{\scriptsize 70 Ry, $8\times8\times8$}\end{tabular} & $C_{11}$ & 465.82 & 467.24 & 463.23 & 0.56 & 0.86 & 0.30 \\
 & $C_{12}$ & 155.50 & 154.77 & 157.80 & 1.48 & 1.96 & 0.47 \\
 & $C_{13}$ & 114.34 & 114.48 & 116.49 & 1.88 & 1.76 & 0.12 \\
 & $C_{33}$ & 465.87 & 466.69 & 464.07 & 0.39 & 0.56 & 0.18 \\
 & $C_{44}$ & 139.02 & 138.74 & 137.19 & 1.32 & 1.12 & 0.20 \\
 & $C_{14}$ & 19.30 & 19.44 & 19.54 & 1.24 & 0.51 & 0.73 \\
 & $C_{66}$$^\dagger$ & 155.16 & 156.23 & 152.72 & 1.57 & 2.25 & 0.69 \\
\bottomrule
\end{tabular}

%% file: Figures/be_table.tex
\begin{tabular}{@{}lrrrrrr@{}}
\toprule
 & \multicolumn{3}{c}{12$\times$12$\times$8} & \multicolumn{3}{c}{18$\times$18$\times$12} \\
\cmidrule(lr){2-4}\cmidrule(lr){5-7}
$C_{ij}$ & AiiDA & thermo\_pw & $|\Delta|$ & AiiDA & thermo\_pw & $|\Delta|$ \\
\midrule
$C_{11}$ & 358.94 & 357.26 & 1.68 & 300.76 & 298.84 & 1.92 \\
$C_{12}$ & 12.20 & 13.55 & 1.35 & 59.89 & 61.51 & 1.62 \\
$C_{13}$ & -0.93 & -0.88 & 0.05 & 6.70 & 6.86 & 0.16 \\
$C_{33}$ & 399.66 & 400.90 & 1.24 & 389.66 & 390.41 & 0.75 \\
$C_{44}$ & 170.30 & 169.96 & 0.34 & 159.13 & 158.82 & 0.31 \\
$C_{66}$ & 173.37 & 171.85 & 1.52 & 120.44 & 118.67 & 1.77 \\
\bottomrule
\end{tabular}